\documentclass[aps,pre,twocolumn,superscriptaddress,showpacs,showkeys,nofootinbib]{revtex4-2}

\usepackage{amsmath}
\usepackage{amssymb}
\usepackage{comment}
\usepackage{graphicx}
\usepackage{subfigure}
\usepackage{float}
\usepackage{placeins}
\usepackage{dcolumn}
\usepackage{bm}
\usepackage[T1]{fontenc}
\usepackage[colorlinks=true,linkcolor=blue,urlcolor=blue,citecolor=blue,bookmarks=true]{hyperref}

\graphicspath{{figs/}}

\begin{document}

\preprint{APS/123-QED}

\title{Invasion Percolation in Erd\"os-R\'enyi Networks}

\author{Negin Arghand}
 \affiliation{University of Mohaghegh Ardabili}
 \author{Hosein Mohamadzadeh}
 \email{h.mohammadzadeh@gmail.com}
  \affiliation{University of Mohaghegh Ardabili}
\author{Morteza Nattagh Najafi}%
 \email{morteza.nattagh@gmail.com}
  \affiliation{University of Mohaghegh Ardabili}%

\date{\today}

\begin{abstract}
This article investigates the information propagation patterns of the stochastic invasion percolation model (SIPM) on Erd\"os–R\'enyi (ER) networks, whose behavior is controlled by the average degree $\bar{k}$. The stochastic parameter $z$ represents the size of the list of minimal nodes available for ``infection'' at each step, from which the node to be infected at the next time step is selected randomly. During the growth of the percolating cluster, the time-dependent distribution of $z$ develops a power-law form at a particular stage of the dynamics. Using a branching-ratio analysis, we identify a percolation transition for each value of $\bar{k}$, with critical exponents that depend on $\bar{k}$. At the special point $\bar{k}=\bar{k}_c\equiv2$, where the ER network undergoes a geometrical phase transition, the percolation transition of the SIPM exhibits distinct behavior. The Shannon entropy grows linearly with time, indicating a constant entropy production rate (EPR) in the network. Furthermore, the EPR decreases with system size following a power-law dependence.
\end{abstract}

\maketitle

\section{Introduction}
\label{sec:Introduction}
Understanding how propagation processes unfold on complex networks is a
central problem in network science and statistical physics ~\cite{newman2010networks,Barrat2008,Li2021}. In many networked systems,
propagation is shaped by the local connectivity of nodes, heterogeneity in
the costs or resistances of links, and stochasticity in the choice among
accessible transmission routes ~\cite{Barrat2008,Li2021}. Consequently, a
spreading process may remain localized over part of the parameter space but
can develop into a system-spanning connected structure when the conditions
for large-scale connectivity are met ~\cite{stauffer1994percolation,Li2021}. Identifying the conditions under which this qualitative change occurs is therefore essential for characterizing transport, connectivity, and critical behavior in networks ~\cite{Li2021,Saberi2015}.

Percolation theory as a natural framework for studying connectivity
transitions and the emergence of large-scale transport in disordered systems
and networks has developed into a general framework for
geometrical phase transitions and critical phenomena ~\cite{stauffer1994percolation,newman2010networks,Saberi2015,Li2021,Saberi2015,dorogovtsev2008critical}. In conventional site or bond
percolation, nodes or edges are occupied independently with an externally
prescribed probability, and a giant connected component emerges when this
control parameter crosses a critical threshold ~\cite{stauffer1994percolation,newman2010networks,Li2021}. Percolation-based approaches have provided useful insights into propagation phenomena in complex
networks. This framework has
been widely used to characterize spreading, robustness, and failure phenomena in complex networks, including epidemic propagation, information
transmission, and cascading failures ~\cite{Barrat2008,Li2021,Saberi2015}.  It has been employed to
investigate epidemic spreading and to understand how network
heterogeneity and transmission characteristics influence outbreak
formation and propagation pathways~\cite{PastorSatorras2001,Sander2002,Newman2002,goltsev2012localization}. In the context of
information dissemination, network-based rumor-spreading models have
demonstrated how network topology and local interaction rules affect
the propagation of information~\cite{MorenoEtAl2004}, linking invasion processes to
information dissemination~\cite{PoghosyanPoghosyan2021}. It has also been investigated in the context of cascading processes in complex networks, where local activation mechanisms have been shown to give rise to large-scale propagation events and nontrivial cascade-size distributions~\cite{Watts2002,GleesonCahalane2007}. 

In contrast to conventional percolation, invasion percolation (IP), introduced by Wilkinson and Willemsen, is a dynamical growth model originally developed to describe transport in disordered media~\cite{Wilkinson1983}. In its standard formulation, an invaded cluster grows by successively selecting the accessible edge with the smallest threshold or resistance~\cite{Wilkinson1983,Chayes1985}. This extremal selection rule generates a sequential and adaptive growth process in which the next invasion event depends on the evolving boundary of the cluster. The resulting structures exhibit statistical properties closely related to those of critical percolation, although no external occupation probability is tuned during the growth process~\cite{Chayes1985,stauffer1994percolation}. IP has therefore become an important framework for studying disorder-dominated transport and slow immiscible-fluid displacement in porous media~\cite{Wilkinson1983,Chayes1985}. A similar propagation mechanism can be observed in complex networks, where information leaks from a node $i$, referred to as the Frontier Leakage Node (FLN), characterized by the highest readiness for information leakage (i.e., the minimum resistance $r_i$). More specifically, at each propagation step, information leaks through the FLN, defined as
$i_0 \equiv \underset{i\in\mathcal{F}}{\operatorname{argmin}}, r_i,$
where $\mathcal{F}$ denotes the set of frontier nodes in the network. This mechanism highlights how the competition between frontier nodes with different leakage resistances can give rise to heterogeneous spreading patterns, emergent propagation pathways, and nontrivial information cascade structures. Unlike random walks on complex networks~\cite{Burioni2005,Barrat2008,Cheng2010,Gomez2008}, the invasion dynamics considered here depend on the evolving boundary of the invaded cluster and the weights of its accessible edges. This distinction motivates the use of dynamical and information-based observables to characterize propagation processes on random networks.\\

The Erd\H{o}s--R\'enyi (ER) ensemble provides a minimal random-network
setting for investigating how connectivity shapes transport and spreading
dynamics. In this model, pairs of nodes are connected independently, and the
mean degree \(\bar{k}\) provides a direct control parameter for the network
connectivity ~\cite{Erdos1959,bollobas2001random,newman2010networks,newman2001random}. This
structural simplicity makes ER networks useful for isolating dynamical
effects from additional topological features such as spatial embedding,
strong degree correlations, and community structure. Percolation transitions and finite-size effects in complex networks have been extensively studied~\cite{Li2021,Saberi2015}; however, the combined effects of a history-dependent invasion rule, heterogeneous edge weights, and controlled stochastic selection among near-minimal frontier edges remain less well
characterized. In particular, it is not yet clear how network connectivity
and the dynamically varying number of admissible growth paths jointly affect
the effective invasion threshold, finite-size scaling, and temporal uncertainty of the propagation process.\\

In this work, we investigate stochastic invasion percolation on weighted
Erd\H{o}s--R\'enyi networks in order to clarify how edge-weight heterogeneity, network connectivity, and local stochasticity jointly shape
the propagation process. In contrast to the deterministic extremal rule of
standard invasion percolation, the growth step is selected randomly from a
set of FLNs whose weights lie within a prescribed window above the
instantaneous minimum. This construction introduces controlled stochasticity
while preserving the preference for locally favorable propagation routes. We
examine the weight-resolved invasion probability and use finite-size scaling
to identify an effective dynamical threshold \(r^\ast\) and its dependence
on the mean degree \(\bar{k}\). We further characterize the dynamics of the
admissible frontier through the time-dependent candidate-set size \(z(t)\),
its probability distribution, and the associated branching ratio. Finally,
we quantify the temporal uncertainty generated by the stochastic selection
rule using the Shannon entropy of the candidate-set statistics. These
analyses connect the microscopic frontier-selection mechanism to the macroscopic critical and finite-size behavior of invasion percolation on
random networks.\\

The paper is organized as follows: Section~\ref{sec:Definitions_Motivations_and the Model} introduces the model and provides the motivation for the present study. Section~\ref{sec:measures_of_information_flow_in_complex_networks} presents the observables and analytical measures used to characterize information propagation, including the scaling behavior of the invaded cluster, the candidate-set size, the branching ratio, and the Shannon entropy. Section~\ref{sec:Results} is devoted to the numerical results, where we investigate the percolation transition and its finite-size scaling properties, the dynamical behavior of the candidate-set size, the associated branching-ratio transition, and the entropy production rate. Finally,~\ref{sec:concluding} summarizes our main findings and presents the concluding remarks.

 \section{Definitions, Motivations, and the Model}
 \label{sec:Definitions_Motivations_and the Model}
\subsection{Definition and Motivation}
Consider a graph $G(V,\mathcal{E})$ representing a complex network, where the nodes $v_i\in V$ are the local events, and $e_{ij}\in \mathcal{E}$ is a connection between nodes $i$ and $j$ (no self-connections). Suppose that a spreading process initiates from a single node or a set of nodes. In determining the propagation pattern, the local heterogeneity, transmission costs, and competition among accessible pathways can influence which connection is selected at each step. A common approach to describing propagation on networks is through random-walk dynamics, in which a walker moves from its current node to one of its neighbors according to a prescribed transition probability~\cite{Burioni2005}. Although this framework provides a useful description of diffusion and transport, it does not explicitly account for a growing propagation front in which previously visited nodes remain part of the invaded cluster and the set of accessible connections changes over time. In contrast, threshold-driven growth processes preferentially select connections according to their local costs, the evolution of which is history-dependent, so that each propagation event modifies the accessible frontier~\cite{Barrat2008,Wilkinson1983}.

The propagation of \textit{information} is actually a sequence of \textit{invasion} or \textit{attack} events, such that there is a growing set of \textit{invading-infected} or \textit{burnt}/\textit{occupied} nodes, denoted by \(B_t\) that ``attack'' the uninfected/unoccupied nodes. The configuration of the system is represented by the infection variable $\{h_i\}_{i=1}^N$, where $h_i=0$ ($1$) if the node $i$ is uninfected (infected), and $N$ is the size of the system. For a quick review on the entropy approach for the information spread in random networks, see Appendix~\ref{SEC:InfoSpread}. The progress/advancement of such a \textit{cluster} is primarily determined by its \textit{frontier} (or boundary). Two kinds of boundary are defined for the cluster $B_t$: \(\partial_1 B_t\), which consists of infected nodes that are connected to, at least, one uninfected node, and \(\partial_2 B_t\), which consists of uninfected nodes that are connected to, at least, one infected node. To make everything mathematical, we define 
\begin{equation}
\phi^{(1)}_i(t)\equiv h_i(t)\left(k_i-\sum_jA_{ij}h_j(t)\right).
\end{equation}
In the above equation $A_{ij}$ is the adjacency matrix, $k_i\equiv \sum_j A_{ij}$ is the degree of node $i$. We also define 
\begin{equation}
\begin{split}
    \phi^{(2)}_i(t)&\equiv \left(1-h_i(t)\right)\left(k_i-\sum_jA_{ij}(1-h_j(t))\right)
    \\&=\left(1-h_i(t)\right)\sum_jA_{ij}h_j(t).
\end{split}
\end{equation}
A node $i$ is in $\partial_l B_t$ at time $t$ if $\phi^{(l)}_i(t)>0$ ($l=1,2$), and it is either in the \textit{bulk} of $B_t$ or it is unaffected if $\phi_i(t)\equiv \phi^{(1)}(t)+\phi^{(2)}(t)=0$. Then 
\begin{equation}
    \partial_l B_t =
    \left\{
    v_i\in V:
    \phi^{(l)}_i(t)\ne0
    \right\},\ l=1,2.
\end{equation}
The advancement of $B_t$ depends on how an infected node in $\partial_1 B_t$ invades an uninfected node in $\partial_2B_t$.

\begin{figure}
	\centering
	\includegraphics[width=0.5\linewidth]{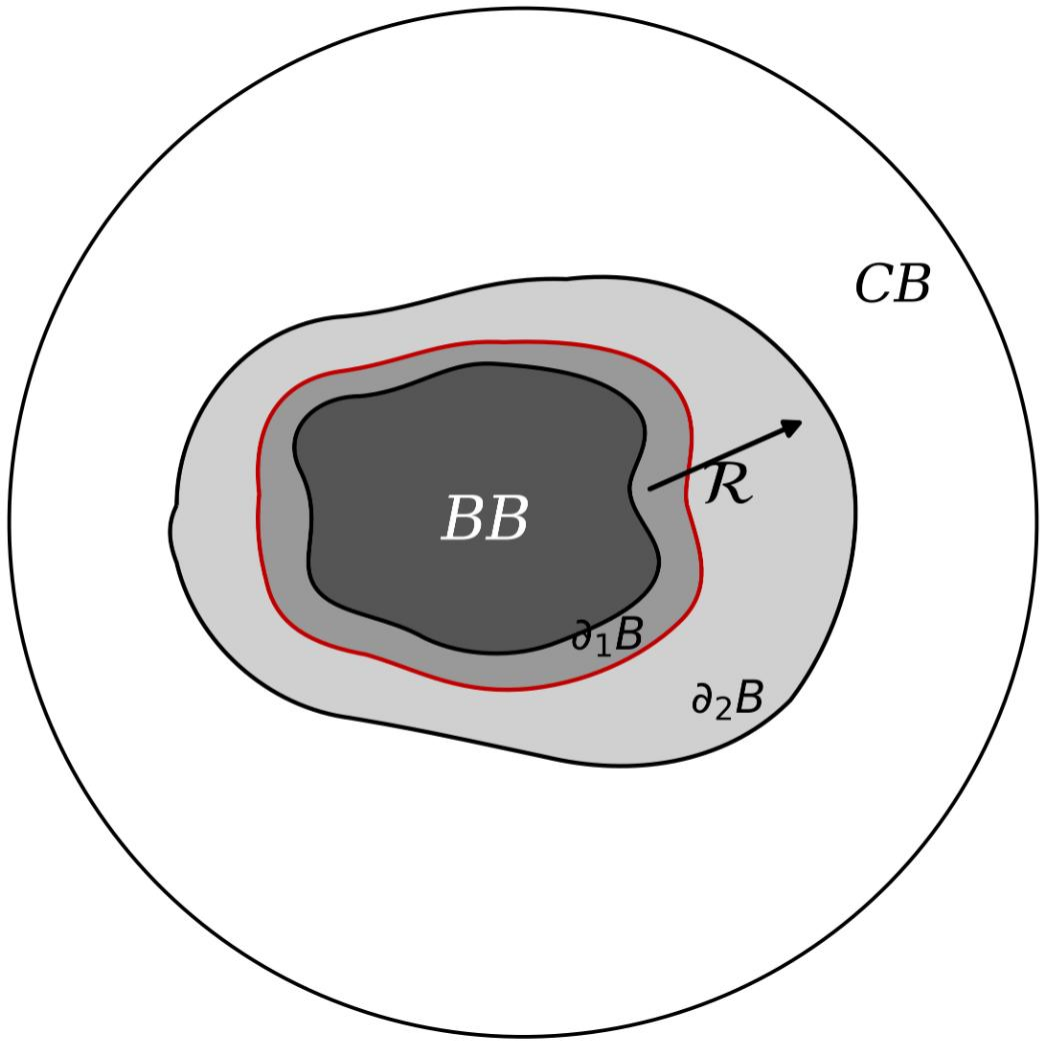}
	\caption{Schematic representation of the burned region and its boundaries in a network. The red contour encloses the burned set $B$, which comprises the burned bulk $BB$ and the inner boundary $\partial_1 B$. Nodes in $BB$ have no unburned neighbors, whereas nodes in $\partial_1 B$ have at least one unburned neighbor. The outer boundary $\partial_2 B$ consists of unburned nodes with at least one burned neighbor, while $CB$ denotes unburned nodes with no burned neighbors. The arrow $\mathcal{R}$ indicates a link connecting the inner and outer boundaries.}
	\label{fig:0}
\end{figure}

The strategy of attack determines the shape of the cluster at any given time. A stochastic attack pattern ends up with various universality classes in regular lattices. This stochasticity is tuned by external parameters, which ends up with percolation universality class for short range interactions~\cite{grassberger1983critical}. Another type of stochasticity (considered in this paper) is regarding the order of nodes from which the information leakage (the attack) takes place. To this end one attributes a \textit{resistance} factor to each link between $i$ and $j$, represented by $r_{ij}$. These edge \textit{weights} represent the local propagation cost or resistance associated with each connection. The information leakage (attack) takes place through, or in the vicinity of the links with smallest resistance. Let the set of candidate links connecting the two layers, $\partial_1 B_t$ and $\partial_2 B_t$, be defined as
\begin{equation}
\mathcal{R}(t)\equiv \{e_{ij}\in\mathcal{E}|i\in \partial_1B_t,j\in\partial_2B_t\}.
\end{equation}
One possible approach is to select the leakage link through which the attack propagates according to the following rule:
\begin{equation}
\mathcal{R}_{\text{min}}(t)\equiv \text{min}_{r(e_{ij})}\{e_{ij}\in \mathcal{R}(t)\}.
\label{eq:R}
\end{equation}
A schematic representation of this strategy is shown in Fig.~\ref{fig:0}, where BB refers to \textit{bulk burnt} nodes, while CB refers to a compliment set consisting of unburnt nodes with no neighboring burnt nodes. Then $\mathcal{R}$ shows the set of links between $\partial_1 B$ and $\partial_2 B$, from which a leakage link is selected according to Eq.~\eqref{eq:R}. A key advantage of this approach is its self-organizing nature, as it does not require tuning any external parameters, in contrast to other methods based on hierarchical attacks~\cite{grassberger1983critical}. Moreover, this strategy relies on the resistance of individual agents to information flow, a concept with broad applications in social sciences ~\cite{dodds2009analysis,centola2007cascade} and other networks~\cite{Newman2002,PastorSatorras2001}. For a review on the spectral representation of random walks on networks, see Appendix~\ref{SEC:RW}\\

The aim of this work is to understand how network connectivity (the mean degree) influences the stochastic invasion process on undirected weighted Erdős--Rényi networks ($G_{\text{ER}}(V,\mathcal{E})$). We will focus on the exponents of the percolation transition in such a system, and also the statistics of local cluster mass:
\begin{equation}
x(t)\equiv \sum_ih_i(t),   
\label{eq:xt} 
\end{equation}
together with the branching ratio to be defined in the following sections. We also study the Shannon entropy of the distribution function of the quantities of interest+, especially its dependence on the size of the system to characterize the temporal uncertainty of the dynamics, and examine how its growth rate depends on the network parameters. 

\subsection{The Model}
For constructing an ER network $G_{\text{ER}}(V,\mathcal{E})$, we connect each pair of nodes independently with probability $p_{\mathrm{ER}}$, with an expected average degree $\bar{k} = p_{\mathrm{ER}}(N - 1) \approx p_{\mathrm{ER}}N$ for
large $N$'s~\cite{bollobas2001random}. After generating the network, each existing edge $e = (i, j) \in E$ is assigned
an independent random weight $r_{ij}$ drawn uniformly from the interval $[0, 2\sigma]$. We consider
the case $\sigma = \frac{1}{2}$ in this paper. For the ER network, the connectivity is controlled by the
largest eigenvalue of the adjacency matrix $\lambda$, which is given by $\lambda = \sigma p_{\mathrm{ER}}N \approx \sigma \bar{k}$. The ER network becomes critical at $\lambda=1$ ($\bar{k}=2$ here), at which the
system transits from the stable absorbing fixed point $x^* = 0$ to non-zero $x^*$ values~\cite{chung2006complex}. The critical point of Erdős–Rényi networks marks a fundamental change in their dynamical behavior, with the spectral threshold providing a criterion for the stability of the absorbing state and the emergence of nonzero stationary states~\cite{pastor2015epidemic, rahimi2021role}. The criticality of the ER network at $\lambda=1$ thus identifies $\bar{k}_c=2$ as a characteristic connectivity threshold, separating two distinct dynamical regimes~\cite{bollobas2012simple, erdHos1960evolution}. Below this threshold, the absorbing state remains stable, whereas above it, sustained activity becomes possible~\cite{moosavi2017refractory}.
This distinction reflects the fundamental role of the spectral
properties of network connectivity in governing collective
dynamical behavior~\cite{restrepo2006characterizing}. In the present study, this critical connectivity serves as a reference point for investigating how the structural properties of ER networks influence the scaling behavior, dynamical fluctuations, and information production of stochastic invasion.\\

To incorporate controlled stochasticity into the invasion process, the deterministic minimum-weight rule is replaced by a random selection among admissible frontier edges. At each time step, the selected edge is drawn uniformly from a set of near-minimal edges, denoted by \(\mathcal{R}^*_{\text{min}}(t)\) according to Eq.~\eqref{eq:R} with a simple generalization: it contains a window:
\begin{equation}
\mathcal{R}^*_{\text{min}}(t)\equiv \{e_{ij}\in \mathcal{R}(t)|r_{\text{min}}(t)\le r(e_{ij})\le (1+a)r_{\text{min}}(t)\},
\label{Eq:R2}
\end{equation}
where $a$ is a fixed positive parameter that determines the width of the stochastic selection
window, and 
\begin{equation}
r_{\min}(t) = \min_{e\in\partial_1 B_t} \{r(e_{ij})\}.
\end{equation}
We notice that \(a\) sets the range of edge weights eligible for selection, while \(z(t) = |\mathcal{R}_{\text{min}}^*(t)|\) specifies the number of admissible candidate edges at time $t$ and evolves with the invasion frontier. It is a dynamical quantity determined by the instantaneous invasion front and the distribution of edge weights. By monitoring $z(t)$, we characterize the temporal evolution of the number of locally admissible propagation choices and examine its relation to the resulting spreading pattern. 
One edge is selected uniformly at random from $\mathcal{R}^*_{\text{min}}(t)$:
\begin{equation}
    \Pr(e_t=e\mid\mathcal{R}^*_{\text{min}}(t))=
    \begin{cases}
        \dfrac{1}{z(t)}, & e\in\mathcal{R}^*_{\text{min}}(t),\\[6pt]
        0, & e\notin\mathcal{R}^*_{\text{min}}(t).
    \end{cases}
\end{equation}
and the unburnt node connected to
the selected edge is subsequently burnt. The process is repeated until the target node is reached. This process is closely reminiscent of IP dynamics on graphs.\\

\begin{figure}[H]
    \centering
    \begin{minipage}[b]{0.8\linewidth}
        \centering
        \includegraphics[width=\linewidth]{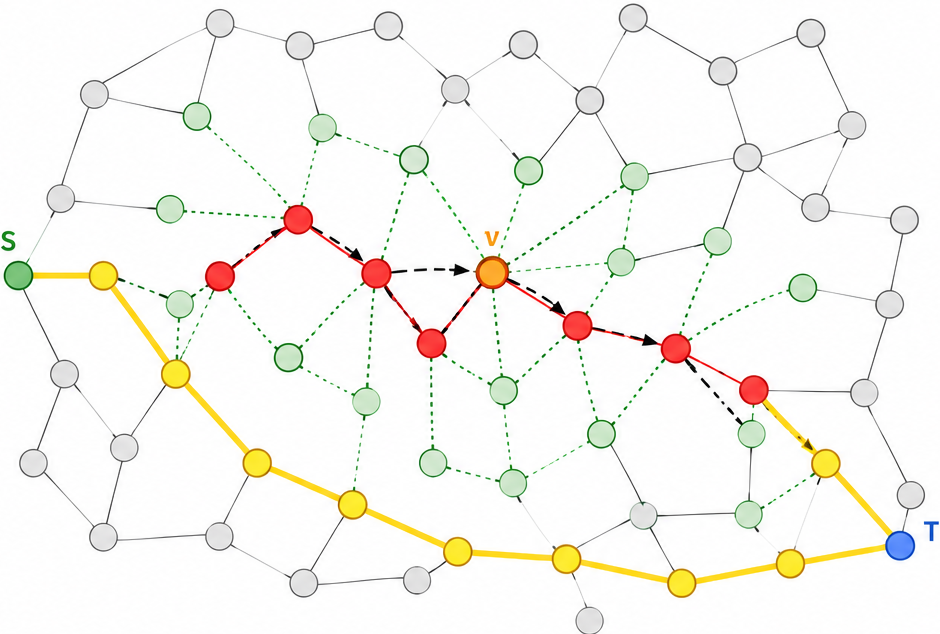}
        \label{fig:101a}
    \end{minipage}
    \vspace{0.06cm}
    
    \begin{minipage}[b]{0.97\linewidth}
        \centering
        \includegraphics[width=\linewidth]{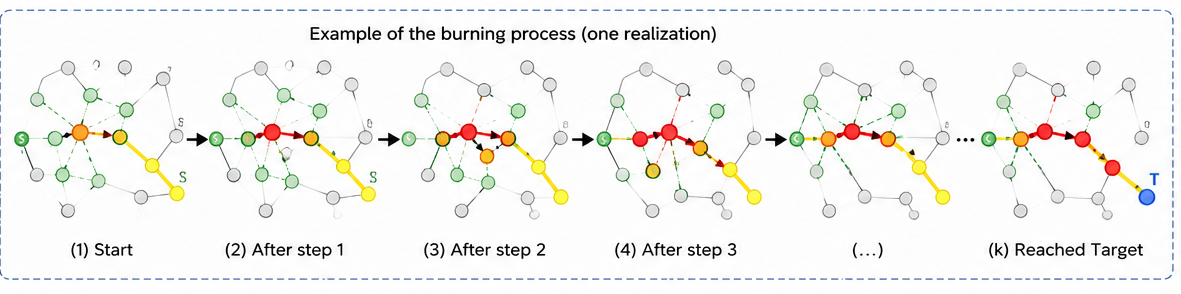}
        \label{fig:101b}
    \end{minipage}
    
    \caption{A single realization of the network burning process. At each step, eligible neighbors of all burned nodes (those within a specified interval) are collected, one is chosen randomly, and the process continues until the target is reached. The burning order and the shortest path (shown in yellow) are displayed for comparison.}
    \label{fig:setup}
\end{figure}

\begin{figure*}[t]
\centering

\subfigure[\label{fig:2_a}]
{
\includegraphics[width=0.25\textwidth]{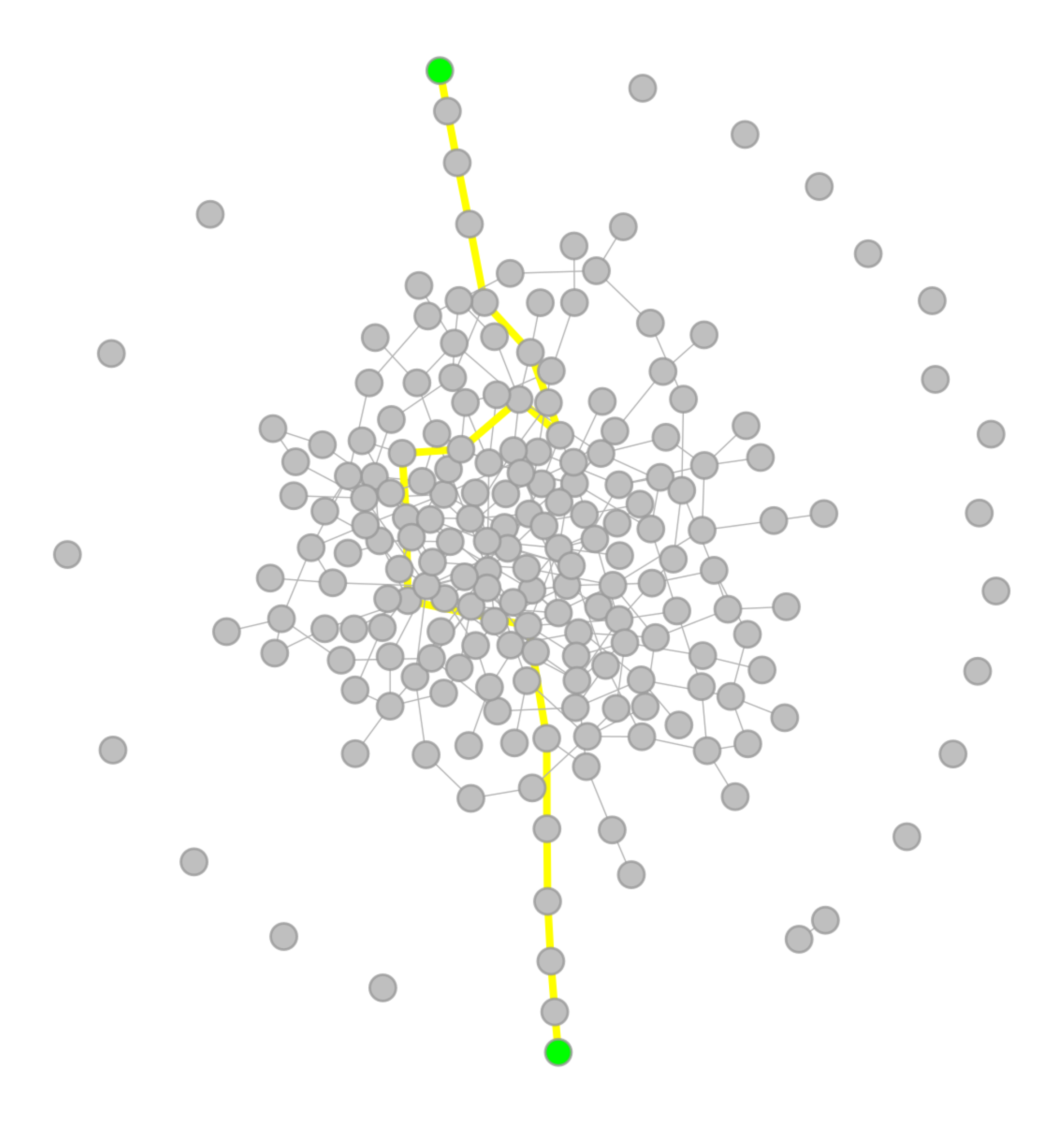}
}
\hspace{0.1cm}
\subfigure[\label{fig:2_b}]
{
\includegraphics[width=0.25\textwidth]{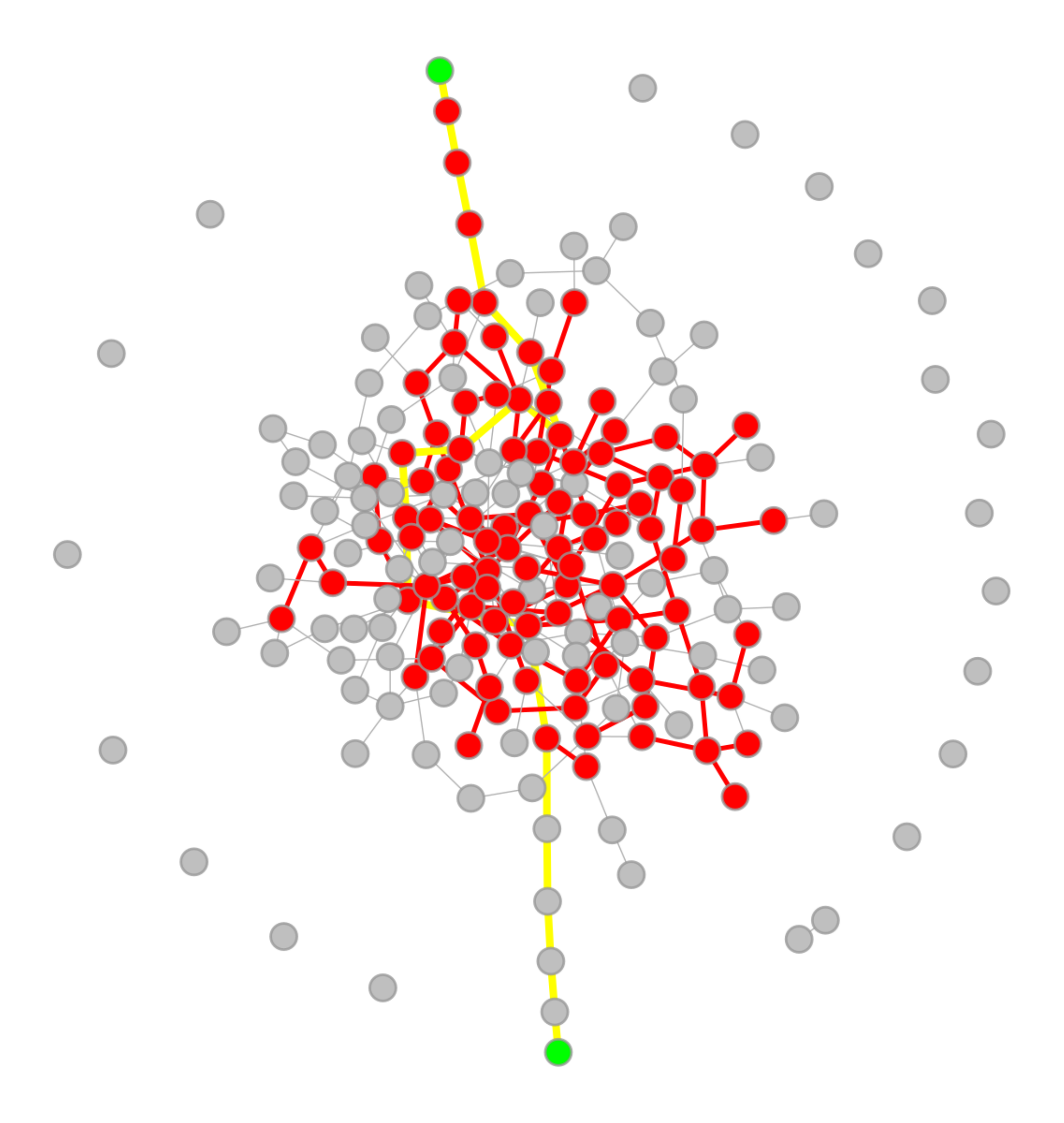}
}
\hspace{0.1cm}
\subfigure[\label{fig:2_c}]
{
\includegraphics[width=0.25\textwidth]{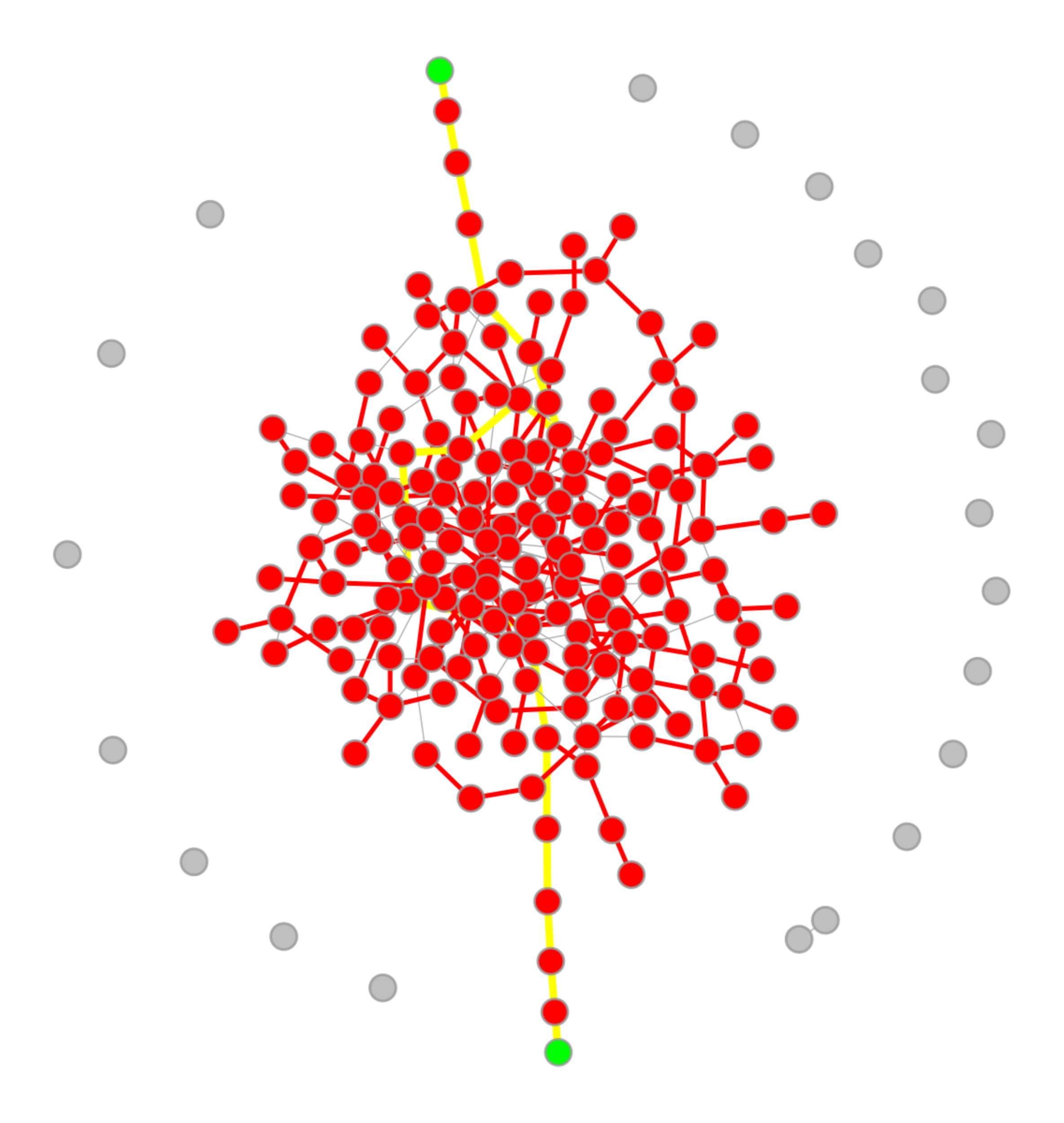}
}

\caption{Evolution of the burning process on a network $(N=200, k=2.5)$ Initial configuration. (b) Intermediate stage. (c) Burning of the target node. The yellow path indicates the shortest path between the source and target nodes.}

\label{fig:Evolusion}
\end{figure*}

The IP progress on regular lattices continues until the growing cluster touches two opposite boundaries defined in the model ~\cite{Wilkinson1983,Chayes1985}, which is equivalent to the formation  of giant component in ordinary percolation set up. To have a similar dynamics here, we identify weighted shortest-path distances in the ER graph. To this end, we first consider a path of length $l$ between nodes $j$ and $k$ as finite sequence of vertices $p^{(l)}_{jk}\equiv (v_0,v_1,v_2,...,v_l)$ so that $v_i\in V$ for $i=0,1,2,...,l$, $v_0=j$ and $v_l=k$ and $(v_{i-1},v_i)\in \mathcal{E}$. The corresponding edge set is then $\mathcal{E}_{p^{(l)}_{jk}}=\{e_{v_0v_1},e_{v_1,v_2}...,e_{v_{l-1},v_l}\}$. Then the associated weighted distance $\text{wd}^{(l)}_{jk}$ is defined as
\begin{equation}
\text{wd}\left(p^{(l)}_{jk}\right)\equiv \sum_{e_m\in \mathcal{E}_{p^{(l)}_{jk}}}r\left(e_m\right).
\end{equation}
The weighted shortest path, or chemical path (cp) is defined as the path with minimal $\text{wd}$: 
\begin{equation}
\text{cp}_{jk}\equiv  \text{min}_{\text{wd}\left(p^{(l)}_{jk}\right)}\{p^{(l)}_{jk}\},
\end{equation}
and the weighted shortest path distance, or chemical path distance is its corresponding length:
\begin{equation}
\ell_{\text{min}}(j,k)\equiv \left|\text{cp}_{jk}\right|.
\end{equation}
After assigning the edge weights, we compute the weighted shortest-path distances ($\ell_{\text{min}}$) between all connected pairs of nodes using Dijkstra's algorithm~\cite{newman2010networks, dijkstra2022note}. The pair with the largest finite weighted shortest-path distance is selected as the source and target nodes, respectively:
\begin{equation}
(v_S,v_T)\equiv \text{max}_{\ell_{\text{min}}(v_j,v_k)}\{v_j,v_k\in V\}.
\end{equation}
If there are two or more pairs with equal maxiaml distance, then the pair is selected randomly between them. The invasion process is then initiated from the source node $v_S$ and proceeds until the target node $v_T$ is reached, i.e. percolation time, and the associated cluster is called the percolation cluster. A schematic example of this stochastic frontier-selection rule is shown in Fig.~\ref{fig:setup}. The temporal evolution of the burning process, from the initial configuration to the stage at which the target node is reached, is illustrated in Fig.~\ref{fig:Evolusion}.

\section{measures of information flow in complex networks}
\label{sec:measures_of_information_flow_in_complex_networks}
In this paper, we investigate how the edge-weight variable $r$, the average degree $\bar{k}$, and the dynamical candidate-set size $z(t)$ together shape information propagation on ER networks. First, we consider the giant component of burnt cluster, which is defined as the burnt cluster size at the percolation transition point $t_{\text{perc}}$ at which the target node is affected (see Eq.~\eqref{eq:xt} for $x(t)$):
\begin{equation}
N_g\equiv \mathbb{E}\left[x(t=t_{\text{perc}})\right].
\end{equation}
This quantity depends generally on $\bar{k}$ and the system size $N$. For fixed $\bar{k}$, one expects the finite system size relation 
\begin{equation}
N_g(\bar{k},L)\propto N^{\zeta_{\bar{k}}},
\label{eq:xPL}
\end{equation}
where $\zeta_{\bar{k}}$ is some $\bar{k}$-dependent exponent.\\

Moreover, one may examine whether the system exhibits a percolation transition at a critical value $r^*$, how this threshold depends on the network connectivity, and whether the transition obeys finite-size scaling. To quantify the dependence of the burning process on the edge weights, we divide the interval $[0, 1]$ into discrete bins
and define
\begin{equation}
	p(r_\ell) =
	\frac{n_{\mathrm{burn}}(r_\ell)}
	{n_{\mathrm{all}}(r_\ell)}
	, \label{Eq:prBurn}
\end{equation}
where $n_{\mathrm{burn}}(r_\ell)$ denotes the number of burnt edges whose weights fall within bin $\ell$ at the percolation time, and
$n_{\mathrm{all}}(r_\ell)$ denotes the total number of network edges whose weights fall within the same bin. Generally, $	p(r)$ shows scaling behaviors in terms of the system size. To analyze the critical behavior at the transition point, we employ the finite-size scaling ansatz
\begin{equation}
	\left[1-p(r)\right]N^{-\eta}
	=
	g\left[(r-r^{*})N^{1/\nu}\right],
    \label{eq:sc}
\end{equation}
where $r^{*}$ is the percolation threshold, $\eta$ is the scaling exponent associated with the order parameter, $\nu$ is the correlation
length exponent, and $g$ is a scaling function. These exponents will be calculated in the next section.\\

To characterize the stochastic invasion dynamics, we also analyze the statistical behavior of the number of admissible frontier edges,
denoted by $z(t)$. In particular, we examine the probability distribution of $z$ at a characteristic propagation time $t$, i.e. $P(z,t)$. To further characterize the fluctuations of the dynamical candidate-set size, we compute the probability distribution  at different propagation times. Especially, we will show that there is a crossover time, where $P(z,t)$ shows scaling behavior:
\begin{equation}
	P(z,t^*)=z^{-\tau(\bar{k})}f_{\text{cut}}(z/L),
    \label{eq:scz}
\end{equation}
where $\tau(\bar{k})$ is a degree-dependent scaling exponent and $f_{\mathrm{cut}}$ is a finite-size cutoff function. The quantity $t^{*}$ denotes a characteristic propagation time, while $L$ represents the characteristic size used in the finite-size scaling analysis.\\

In addition, we analyze the branching ratio and entropy-based measures to quantify the structural and informational complexity of the spreading clusters~\cite{Gomez2008,omar2020survey}. Using the stochastic invasion protocol defined in Sec.~\ref{sec:Definitions_Motivations_and the Model}, we quantify the information flow through several structural and
informational observables. To characterize the evolution of the admissible invasion frontier, we examine the branching ratio associated with the temporal changes in the candidate-set size \(z(t)\). It is defined as~\cite{harris1963theory,habibollahi2023critical}
\begin{equation}
	b(z) \equiv
	\mathbb{E}\left[
	\frac{z(t+1)}{z(t)}
	\middle| z(t)=z
	\right],
	\label{eq:branching_ratio}
\end{equation}
where $\mathbb{E}\left[ A \middle| B \right]$ is expectation value of the observable $A$, given the condition $B$. This quantity measures the average relative change in the number of admissible frontier nodes between two consecutive steps. For each independent network realization and edge-weight assignment, these observables are calculated during the invasion process and subsequently averaged over the ensemble. When $b(z)>1$ ($b(z)<1$) the times series of $z$ increases (decreases), so that $b(z^*)=1$ identifies a fixed point. This is equivalent to
\begin{equation}
	\mathbb{E}\left[z(t+1)\mid z(t)=z^*\right]=z^*.
    \label{eq:fixPoint}
\end{equation}
The fixed point \(z^*\) represents a balance between the creation and depletion of admissible frontier nodes. 
To quantify the temporal uncertainty generated by the stochastic selection rule, we compute the Shannon entropy associated with the probability distribution of the dynamical candidate-set size $z(t)$. The entropy is defined as
\begin{equation}
	S(t) = -\sum_{z} P(z,t) \ln P(z,t).
\end{equation}
This quantity characterizes the temporal heterogeneity and informational complexity of the stochastic propagation process. 

\section{Results}
\label{sec:Results}
We investigate the scaling properties of the proposed dynamics on Erdős–Rényi networks through extensive numerical simulations, considering for various average degrees( $\bar{k}$) and network sizes ($N$) for each parameter set. 

\subsection{Self-organized percolation transition}
\begin{figure}[t]
 	\centering
 	\includegraphics[scale=1]{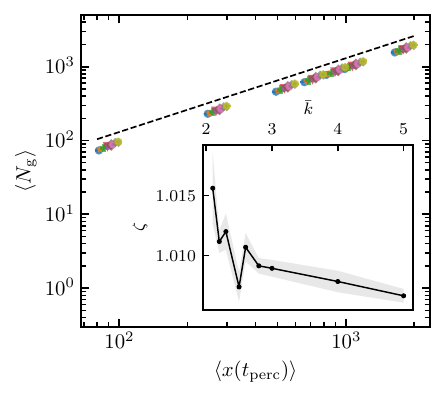}
 	\caption{main panel: Different markers represent different values of $\bar{k}$: circles ($\bar{k}=2.1$), stars ($\bar{k}=2.2$), filled plus signs ($\bar{k}=2.3$), downward-pointing triangles ($\bar{k}=2.5$), pentagons ($\bar{k}=2.6$), diamonds ($\bar{k}=2.8$), hexagons ($\bar{k}=3$), filled crosses ($\bar{k}=4$), and hexagons ($\bar{k}=5$). The inset shows the scaling exponents obtained from the fits as a function of $\bar{k}$, with error bars indicating their uncertainties.}
 	\label{fig:bgcc}
 \end{figure}

We first examine the size distribution of the giant component of the burnt cluster ($N_g$) across all considered average degrees $\bar{k}$, Eq.~\eqref{eq:xPL}. In Fig.~\ref{fig:bgcc} we show that this quantity exhibits a power-law scaling behavior. Following ~\eqref{eq:xPL}, we extract the corresponding scaling exponents for different values of $\bar{k}$. The extracted exponents remain close to unity for all considered average degrees and exhibit a slight decrease with increasing $\bar{k}$. This exponent approaches unity at large $\bar{k}$ values, while it is $\zeta_{\bar{k}=2}=1.015\pm 0.003$ at the critical $\bar{k}$ (inset of Fig.~\ref{fig:bgcc}).

\begin{figure*}
	\centering
	\includegraphics[scale=0.9]{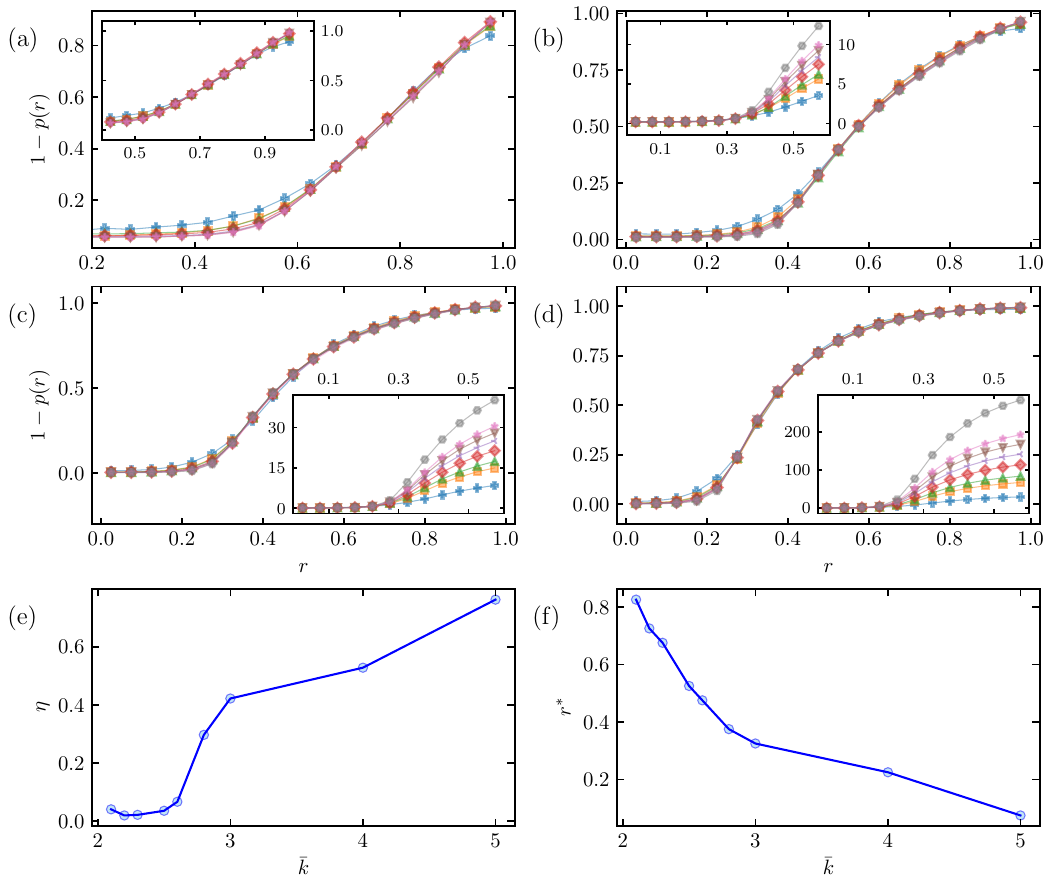}
	\caption{Finite-size scaling analysis of the burning process for representative average degrees $\bar{k}=2.1$, 3, 4, and 5. Panels (a)–(d) show the rescaled order parameter $[1-p(r)]N^{-\eta}$ as a function of $r$ for different system sizes $N$, with the common intersection identifying the percolation threshold $r^*$. The insets show $r$ versus $[1-p(r)]N^{-\eta}$. In panels (a)–(d) and their insets, the legend follows the order $\bar{k}=2.1$, 2.2, 2.3, 2.5, 2.6, 2.8, 3, 4, and 5, from bottom to top in inset (d). Panels (e) and (f) show $\eta$ and $r^*$, respectively, as functions of $\bar{k}$.}
	\label{fig:pr}
\end{figure*}

Following Eq.~\eqref{eq:sc}, to further characterize the network structure and investigate the percolation transition, we examine the scaling behavior for different network sizes $N$, at each fixed value of $\bar{k}$ (see Fig.~\ref{fig:pr}). The resulting scaling exponents $\eta$ and crossover values $r^{*}$ are presented in \ref{fig:pr}e and \ref{fig:pr}f, respectively. We find that $\eta$ decreases to zero as $\bar{k}\to 2^+$, showing a logarithmic divergence, while $r^{*}$ decreases with increasing average degree ($\bar{k}$). This suggests an earlier onset of the transition in more densely connected networks. Moreover, we see that a power-law dependence for $\bar{k}>2$ is replaced with a logarithmic relation at $\bar{k}=2$, i.e. the model shows a considerable change when the support becomes critical.

\subsection{Dynamical Transition}
\begin{figure}
	\centering
	\includegraphics[scale=1]{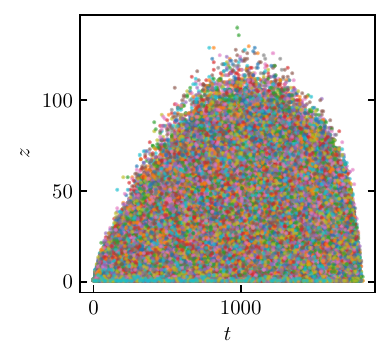}
	\caption{Ensemble-averaged temporal evolution of the dynamical candidate-set size $z(t)$, representing the number of admissible frontier edges, for a network with $N=2000$ and average degree $\bar{k}=2.5$. The results are averaged over $3600$ independent realizations, with the stochastic selection-window parameter fixed at $a=0.1$.}
	\label{fig:zt}
\end{figure}

\begin{figure}
	\centering
	\includegraphics[scale=1.0]{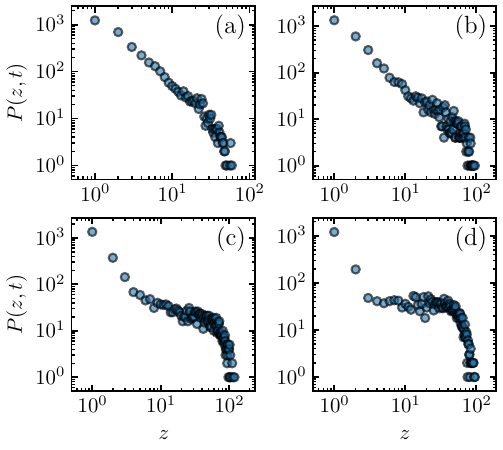}
	\caption{Probability distributions $P(z,t)$ of the dynamical candidate-set size $z$ at different propagation times for a network with $N=2000$ and average degree $\bar{k}=2.5$. Panels (a)–(d) correspond to $t=300$, 600, 1200, and 1600, respectively. The distributions are obtained from 3600 independent realizations, with both axes on logarithmic scales. Two effective scaling regimes are observed, characterized by distinct power-law slopes.}
	\label{fig:pz}
\end{figure}

\begin{figure*}
	\centering
	\includegraphics[scale=0.8]{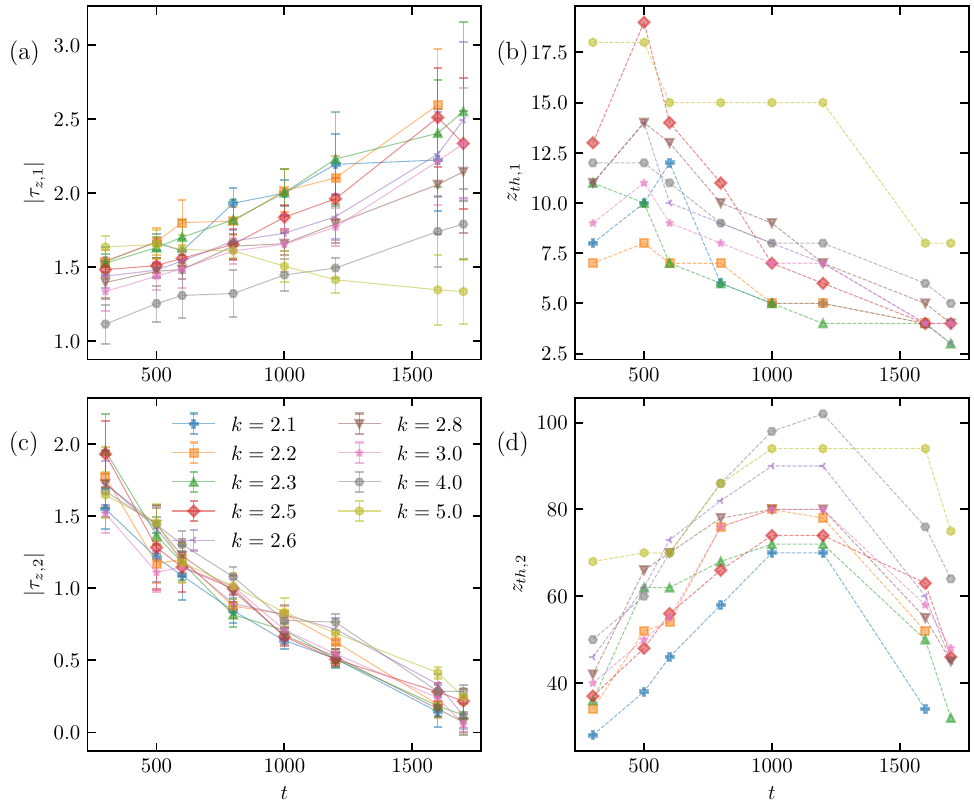}
	\caption{Scaling exponents and crossover values associated with the two effective scaling regimes of the candidate-set size distributions. Panels (a) and (c) show the positive exponents $\tau_{z,1}$ and $\tau_{z,2}$, respectively, obtained from the negative slopes of the first and second scaling regimes. Panels (b) and (d) show the corresponding crossover values $z_{\mathrm{th},1}$ and $z_{\mathrm{th},2}$, respectively. Error bars represent the standard deviations across independent realizations. The legend shown in panel (c) applies to all four panels.}
	\label{fig:exZ}
\end{figure*}

The temporal evolution of $z$ exhibits a bell-shaped profile, reaching a peak at intermediate times as the burned cluster grows, followed by a decline due to the target-imposed limitation Fig.~\ref{fig:zt}. Then we show that the probability distributions of $z$, evaluated at different propagation times, exhibit two scaling regimes for most times, with exponents  $\tau_{z,1}$ and $\tau_{z,2}$ consistent with ~\eqref{eq:scz}. The crossover between two regimes is named as $z_{\mathrm{th},1}$, while the crossover value towards the finite size effects is denoted by $z_{\mathrm{th},2}>z_{\mathrm{th},1}$. These exponents and crossover values are shown in Fig.~\ref{fig:pz}. Both crossover values also reach their maxima at intermediate times and decrease toward the beginning and end of the process.  The first regime, at small $z$, is dominated by statistical fluctuations and boundary effects due to the limited size of the invasion front. The second regime, at larger $z$, reflects the self-similar behavior of the expanding front. The exponent $\tau_{z,1}$ falls within the range $1.0 \lesssim \tau_{z,2} \lesssim 2.5$., while $\tau_{z,2}$ is in the range $1.5 \lesssim \tau_{z,2} \lesssim 2.0$. The exponent $\tau_{z,1}$ is an increasing (a decreasing) function of time for all $\bar{k}$ values as shown in Fig.~\ref{fig:exZ}. The existence of scale-invariant distribution is a fingerprint of dynamical transition between growing and absorbing states, the fact that can also be observed in the behavior of $z_{\mathrm{th},2}$ as a measure of the extent of fluctuations of $z$. The fact that $\lim_{\text{large time}}\tau_2(\bar{k}\to 2)$ is almost zero, signals the fact that the fluctuations of $z$ becomes large and larger as we approach the critical point (logarithmic decay).

\subsection{Quantifying the percolation transition: a branching ratio analysis}
\begin{figure*}
	\centering
	\includegraphics[scale=0.8]{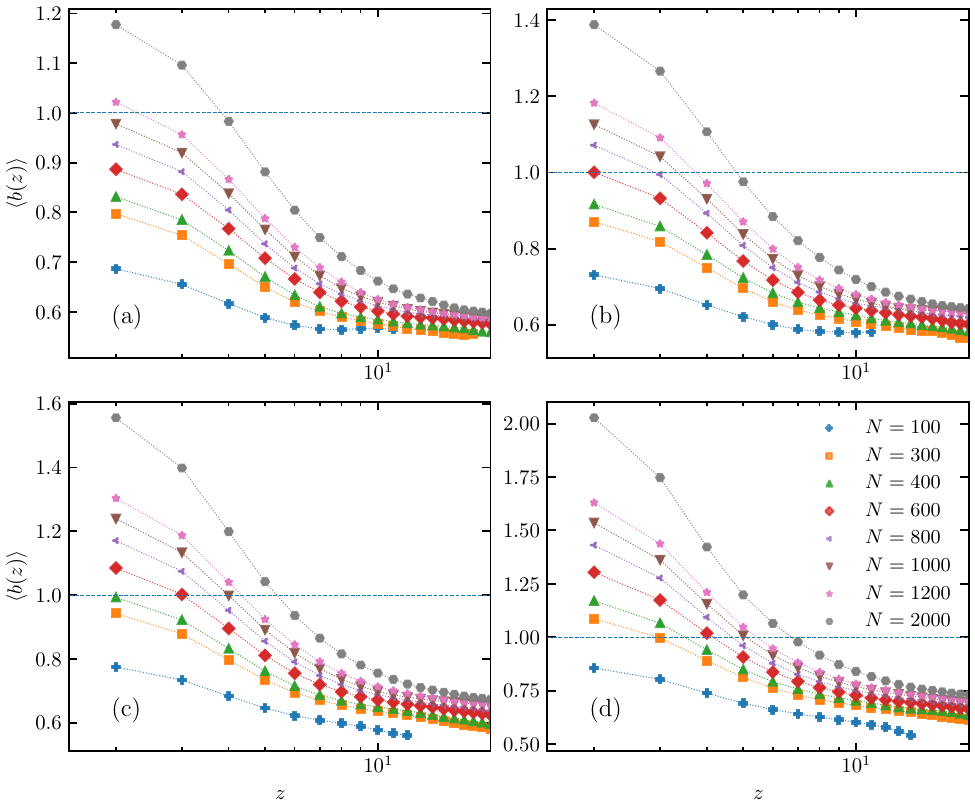}
	\caption{Average branching ratio $b(z)$ as a function of the dynamical candidate-set size $z$ for different system sizes $N$ and representative average degrees: (a) $\bar{k}=2.1$, (b) $\bar{k}=2.6$, (c) $\bar{k}=3$, and (d) $\bar{k}=4$. The branching ratio is calculated from the temporal evolution of $z(t)$ according to Eq.~\eqref{eq:branching_ratio}. The legend shown in panel (d) applies to all four panels.}
	\label{fig:br}
\end{figure*}

\begin{figure*}
\centering

\subfigure[\label{fig:Rbr_a}]
{
\includegraphics[scale=0.8]{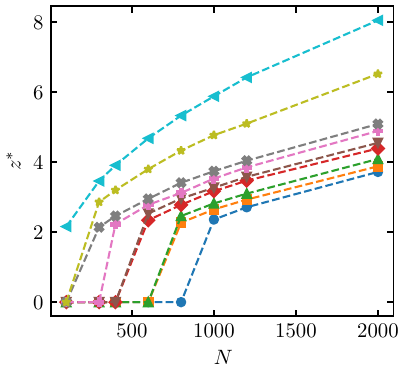}
}
\hspace{0.01cm}
\subfigure[\label{fig:Rbr_b}]
{
\includegraphics[scale=0.8]{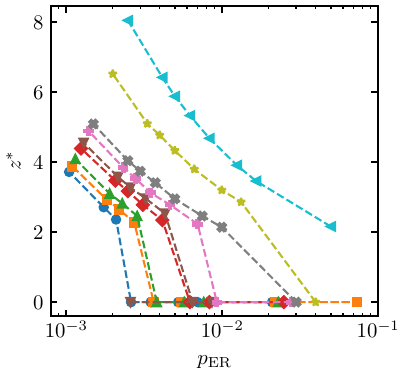}
}
\hspace{0.01cm}
\subfigure[\label{fig:Rbr_c}]
{
\includegraphics[scale=0.8]{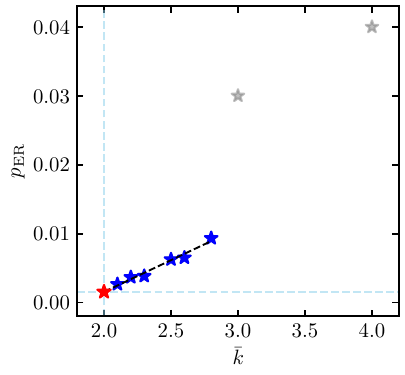}
}
\caption{Finite-size dependence of the dynamical fixed point $z^{*}$. (a) Fixed-point value $z^{*}$ as a function of the system size $N$ for different average degrees $\bar{k}$. (b) Dependence of $z^{*}$ on the rescaled connectivity $p_{\mathrm{ER}}=\bar{k}/N$ in a log–linear representation. In panels (a) and (b), the curves are ordered from bottom to top according to $\bar{k}=2.1$, 2.2, 2.3, 2.5, 2.6, 2.8, 3, 4, and 5. For each average degree, the threshold $p_{\mathrm{ER}}^*$ marks the onset of a nonzero fixed point. (c) Threshold values $p_{\mathrm{ER}}^*$ as a function of $\bar{k}$. Blue symbols indicate the values obtained from the numerical results and used to identify the linear regime. The red symbol represents the extrapolated threshold at $\bar{k}=2$, yielding $p_{\mathrm{ER}}^*(\bar{k}=2)=0.0015\pm 0.0003$.}
\label{fig:Rbr}
\end{figure*}

Following ~\eqref{eq:branching_ratio} and ~\eqref{eq:fixPoint} , the branching ratio and the corresponding fixed-point value $z^{*}$ are calculated for different values of $\bar{k}$ and $N$ (Figs.~\ref{fig:br}, Fig.~\ref{fig:Rbr}). A nonzero fixed point emerges beyond a characteristic system size and increases with $N$. To characterize this behavior in terms of network connectivity and system size, we use the link density $p_{\text{ER}}$ defined earlier as $\frac{\bar{k}}{N}$.

Figure.~\ref{fig:br} shows clearly that $z^*$ is strictly zero up to critical value $p_{\text{ER}}^c$, above which it starts to grow (Fig.~\ref{fig:Rbr_a} in terms of $N$, and Fig.~\ref{fig:Rbr_b} in terms of $p_{\text{ER}}^c$). Figure~\ref{fig:br} shows that $z^{*}$ becomes nonzero below $p_{\text{ER}}^c$, separating the zero and nonzero fixed-point regimes. This percolation transition reflects a change in the balance between the creation and depletion of admissible frontier nodes, allowing the candidate set to attain a finite characteristic size.
Finally, Fig.~\ref{fig:Rbr_c} further shows an approximately linear dependence of $p_{\text{ER}}^c$ on $\bar{k}$, indicating that the onset of a nonzero fixed point is governed by the combined effects of network connectivity and system size. The extrapolated value at $\bar{k}=2$ is also shown and represents an extrapolation of the fitted trend, yielding $p_{\mathrm{ER}}^*(\bar{k}=2)=0.0015\pm 0.0003$.

\subsection{Shannon entropy: a constant entropy production rate}
\begin{figure*}
\centering

\subfigure[$N=2000$]{
\includegraphics[scale=1]{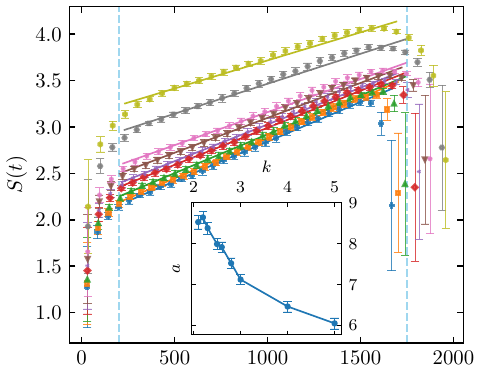}
}
\hfill
\subfigure[$N=1000$]{
\includegraphics[scale=1]{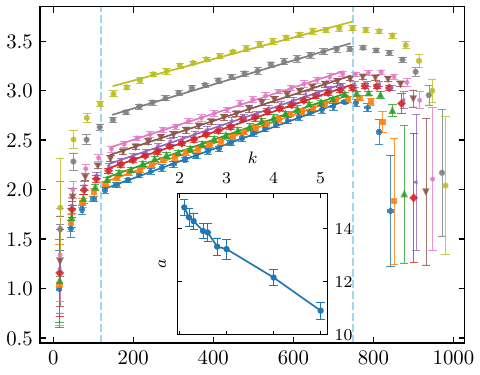}
}

\vskip 0.01cm

\subfigure[$N=600$]{
\includegraphics[scale=1]{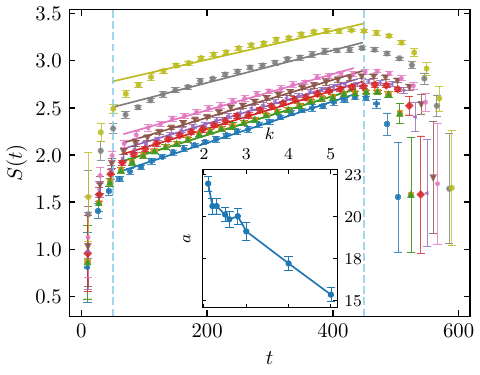}
}
\hfill
\subfigure[$N=100$]{
\includegraphics[scale=1]{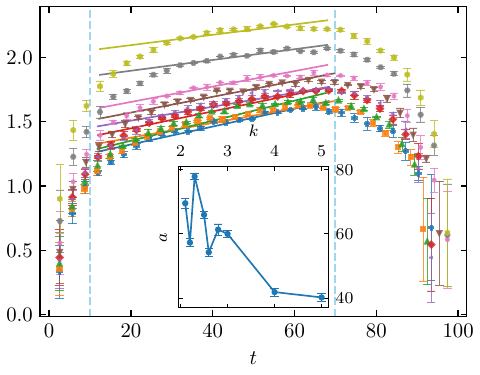}
}

\caption{Entropy of the invasion process as a function of time step $t$ for different system sizes $N$. The main panels show the time evolution of the entropy, with the curves ordered from bottom to top corresponding to $\bar{k}=2.1$, 2.2, 2.3, 2.5, 2.6, 2.8, 3, 4, and 5, respectively. The insets show the corresponding slopes as a function of $\bar{k}$; the vertical-axis values are scaled by a factor of $10^{-4}$.}
\label{fig:entropy}
\end{figure*}

Figure~\ref{fig:entropy} shows the entropy evolution $S(t)$ as a function of time for different system sizes $N$ at fixed $\bar{k}$. The linear growth regime is clearly observed after an initial transient for all system sizes, with the slope $a(\bar{k}, N)$ decreasing systematically as $N$ increases:
\begin{equation}
S(t) = a(\bar{k}, N) t + b(\bar{k}, N),
\end{equation}
where $a(\bar{k}, N) \equiv \partial S/\partial t$ is the entropy production rate (EPR). This indicates that although the invasion process continuously generates information at a constant rate in the intermediate-time regime, the magnitude of this rate is suppressed in larger networks. The suppression arises from the fact that the number of admissible frontier edges $z(t)$ does not grow linearly with $N$ due to the fixed connectivity density $\bar{k}$, thereby reducing the average diversity of available propagation choices per time step.\\

\begin{figure*}
	\centering
	\includegraphics[scale=0.85]{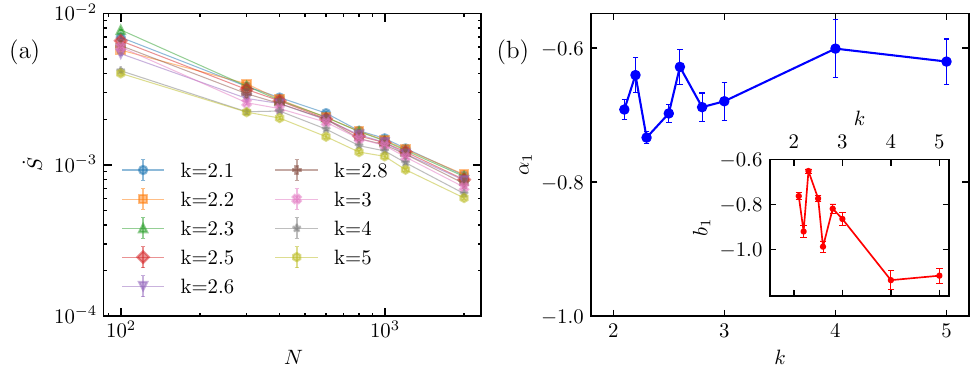}
	\caption{(a) Entropy production rate $\dot{S}(N)$ as a function of system size $N$ for different average degrees $\bar{k}$. Solid lines indicate power-law fits of the form $\dot{S}(N)=A(\bar{k})N^{-\alpha_1(\bar{k})}$. (b) Scaling exponent $\alpha_1(\bar{k})$ and logarithmic amplitude $b_1(\bar{k})=\log A(\bar{k})$, extracted from the power-law fits, as functions of $\bar{k}$. The non-monotonic dependence of $\alpha_1$ on $\bar{k}$ indicates a crossover in the finite-size scaling behavior of the entropy production rate as the network connectivity varies. Error bars represent the uncertainties in the fitted parameters.}
	\label{fig:rate_alphaB}
\end{figure*}

The central result of this analysis is the finite-size scaling of the entropy production rate. As shown in Fig.~\ref{fig:rate_alphaB}a, the EPR decays algebraically with the system size:
\begin{equation}
\ a(\bar{k}, N) = A(\bar{k}) N^{-\alpha_1(\bar{k})}
\label{eq:akn}
\end{equation}
with $A(\bar{k}) > 0$ is a pre-factor, and $\alpha_1(\bar{k})$ is a new $\bar{k}$-dependent exponent, called EPR exponent. The extracted exponents $\alpha_1(\bar{k})$ and the corresponding intercepts $b_1(\bar{k})$ are shown as functions of $\bar{k}$ in Fig.~\ref{fig:rate_alphaB}b. The results confirm that the subextensive scaling is robust across the entire range of average degrees investigated. For all average degrees considered in this work, we find
\begin{equation}
0.6 \lesssim \alpha_1(\bar{k}) \lesssim 0.75.
\end{equation}
Consequently, the entropy production rate takes the form
\begin{equation}
\ \dot{S}(N) = A N^{-\alpha_1}.
\end{equation}
This result implies that, although the entropy continues to grow linearly with time, the rate of information production is progressively suppressed as the system size increases. In particular,
\begin{equation}
\lim_{N \to \infty} \dot{S}(N) = 0,
\end{equation}
indicating that the dynamics becomes asymptotically less efficient at generating new information in the thermodynamic limit. The fact that $0 < \alpha_1 < 1$ is especially noteworthy: the entropy production rate vanishes algebraically, but more slowly than the conventional extensive scaling $N^{-1}$, observed in Fig.~\ref{fig:rate_alphaB}. This subextensive suppression suggests that the information generated by the dynamics is not independently produced by individual degrees of freedom, but is instead governed by collective correlations or long-range dynamical constraints. 

\section{concluding Remarks}
\label{sec:concluding}
In this work, we have established a comprehensive picture of stochastic invasion percolation on weighted Erdős–Rényi networks, uncovering how network connectivity controls the critical properties, temporal organization, and information production of the invasion process.  Our results show that the mean size of the invaded cluster at the target-reaching stage scales almost linearly with its characteristic size, while the finite-size scaling analysis reveals a pronounced dependence of the transition on network connectivity. Specifically, increasing the mean degree systematically shifts the transition threshold toward smaller edge-weight values, indicating that enhanced connectivity facilitates the onset of large-scale propagation. As the network approaches its structural critical point at ($\bar{k}=2$), the scaling behavior changes qualitatively: the exponent ($\eta$) vanishes, and the power-law dependence gives way to logarithmic behavior. The dynamical analysis further reveals distinct scaling regimes in the distribution of the admissible frontier, with time- and connectivity-dependent exponents that characterize the evolving organization of propagation pathways.  Complementarily, the branching-ratio analysis identifies a transition between zero and nonzero fixed-point regimes, with the corresponding critical link density exhibiting an approximately linear dependence on ($\bar{k}$) and an extrapolated value ($p_{\text{ER}}$=0.001530) at ($\bar{k}=2$). Equally significant is the information-theoretic result: although the Shannon entropy grows linearly with time in the intermediate regime, its production rate decays algebraically with system size, with an exponent ($0.6 \lesssim \alpha_1(\bar{k}) \lesssim 0.75$). This subextensive decay, slower than the conventional ($N^{-1}$) scaling, points to the collective organization of information generation rather than independent contributions from individual network elements. Taken together, these findings establish that the topology of an ER network does far more than determine the number of available propagation paths: it fundamentally shapes the critical scaling, dynamical fluctuations, and collective information production of stochastic invasion. These findings reveal a nontrivial connection between network structure, critical phenomena, and information-generating dynamics, providing a unified perspective on stochastic propagation in complex networks.   
In the table~\ref{tab:data} we collected importnt findings and exponents of our model in a single table.
\begin{table*}[t]
	\caption{Exponents and the dependencies.}\label{tab:data}
	\footnotesize
	\setlength{\tabcolsep}{2pt}
	\begin{tabular*}{\textwidth}{@{\extracolsep{\fill}}lllll}
		\toprule
		quantity & Definition & $\bar{k}>\bar{k}_c$ & $\bar{k}=\bar{k}_c$ & Reference \\
		$\zeta$ & Eq.~\eqref{eq:xPL} & almost unity & $1.015\pm 0.003$,\ \text{for}\ $\bar{k}=2.1$ & Fig.~\ref{fig:bgcc} \\[2pt]
		$\eta$ & Eq.~\eqref{eq:sc} & growing with $\bar{k}$ & $\simeq 0$ (logarithmic) & Fig.~\ref{fig:pr}e \\[2pt]	
		$r^*$ & Eq.~\eqref{eq:sc} & decreasing with $\bar{k}$ & $\simeq 1$ &  Fig.~\ref{fig:pr}f \\[2pt]	
		$\tau_1$ & Eq.~\eqref{eq:scz} & increasing (decreasing) with $t$ ($\bar{k}$) & decreasing with $\bar{k}$ &  Fig.~\ref{fig:exZ}a \\[2pt]
		$\tau_2$ & Eq.~\eqref{eq:scz} & decreasing with $t$ and $\bar{k}$ & $\simeq 0$ (large time) &  Fig.~\ref{fig:exZ}c \\[2pt]
		$p_{\text{ER}}^c$ & percolation transition point & linearly increasing with $\bar{k}$ & $0.0015\pm 0.0003$ &  Fig.~\ref{fig:Rbr}c \\[2pt]
		EPR & $\partial S/\partial t$ & constant for all $\bar{k}$ values & constant &  Fig.~\ref{fig:entropy} \\[2pt]
		$\alpha_1$ &Eq.~\eqref{eq:akn} & $0.6 \lesssim \alpha_1(\bar{k}) \lesssim 0.75$ & $0.7\pm 0.02$ &  Fig.~\ref{fig:rate_alphaB} \\[2pt]
		\botrule
	\end{tabular*}
\end{table*}

\bibliography{refs}

\appendix
\section{How does information spreads in networks}~\label{SEC:InfoSpread}
The return probability, $P_{ii}(t)$, is defined as the probability that a random walker returns to its initial node $i$ after $t$ steps. It is closely related to the spectral properties of the underlying network. In particular, for networks with a fractal structure, the return probability follows the scaling relation
\begin{equation}
P_{ii}(t) \sim t^{-d_s/2}
\end{equation}
where $d_s$ denotes the spectral dimension, a quantity introduced by Alexander and Orbach to characterize diffusion on fractal structures~\cite{Burioni2005,Alexander1982}. Another important quantity is the first-passage probability, $F_{ij}(t)$, which describes the probability that a walker starting from node $i$ reaches node $j$ for the first time at step $t$. First-passage properties play an important role in characterizing search processes and transport on networks~\cite{Burioni2005,Cheng2010}.

More generally, the spreading of a random walker is governed by the interplay between the network topology and the underlying dynamical rules. Several complementary quantities can therefore be used to characterize the behavior and efficiency of diffusion processes on complex networks. One such quantity is the entropy rate, introduced by Gómez-Gardeñes and Latora~\cite{Gomez2008}. It quantifies the average information required to describe the evolution of a diffusion process and is sensitive to both the network topology and the transition dynamics. A higher entropy rate generally corresponds to a more random exploration of the network and can be associated with more efficient information spreading. In particular, the entropy rate depends on the movement strategy of the walker, including possible biases toward nodes with specific properties, such as high-degree nodes. This dependence also provides a means of identifying diffusion strategies that optimize information spreading~\cite{Gomez2008}.

Another important aspect of diffusion on complex networks is the possibility of anomalous transport. Unlike classical diffusion, for which the mean-square displacement grows linearly with time, ($\langle x^2 \rangle \sim t$), anomalous diffusion is characterized by a power-law dependence of the form ($\langle x^2 \rangle \sim t^\nu$), where the exponent $\nu$ may differ from unity~\cite{Burioni2005}. In this context, Dechant and co-workers developed a generalized Green--Kubo relation that allows anomalous diffusion coefficients and their associated scaling exponents to be determined from velocity correlation functions, including in systems with long-range or nonstationary correlations~\cite{Dechant2014}. Such results highlight the role of temporal correlations and initial conditions in determining transport properties, and may lead to a time-dependent effective diffusion coefficient.

Beyond characterizing transport, random-walk dynamics can also provide information about the structural organization of networks. In particular, Cheng and Shen demonstrated that diffusion dynamics can be used to uncover community structure by identifying groups of nodes with strong dynamical coherence~\cite{Cheng2010}. Their approach illustrates that community organization is not determined solely by static topological properties: the way information or random walkers propagate through a network can also reveal its underlying structure. Consequently, two nodes that are distant in terms of network topology may still exhibit strong dynamical similarity, providing a complementary perspective on the organization of complex networks~\cite{Cheng2010}.

\section{How does information spreads in networks}\label{SEC:RW}
The spectral properties of a network can be characterized through the eigenvalues $\lambda_O$ and eigenvectors $\phi_i(\lambda_O)$ of an operator $O$ defined on the network. The corresponding spectral density is given by
\begin{equation}
\rho_O(\lambda)\equiv \frac{1}{N} \sum_{\lambda_O} \delta(\lambda-\lambda_O),  
\end{equation} 
which describes the distribution of the eigenvalues over the network. In addition, the local spectral density at node $i$ is defined as
\begin{equation}
\rho_{O,i}(\lambda)\equiv \frac{1}{N} \sum_{\lambda_O} \delta(\lambda-\lambda_O)|\phi_i(\lambda_O)|^2. 
\end{equation} 
This spectrum identifies all the information regarding the diffusion in a complex network~\cite{Burioni2005, chung1997spectral}.\\
To analyze the temporal evolution of diffusion processes, we also introduce the discrete Laplace transform of a time-dependent function $f(t)$, defined as
\begin{equation}
f(\lambda)=\sum_t \lambda^t f(t).
\label{eq:B3}
\end{equation}
The dynamics of a simple random walk on a network can be described by the transition matrix $T$, whose elements are defined as $T_{ij}=A_{ij}/k_i$ (or $T=D^{-1}A$)  where $A_{ij}$ denotes the adjacency matrix and $k_i$ is the degree of node $i$. Thus, $T_{ij}$ represents the probability of a walker moving from node $i$ to node $j$ in one time step. The degree matrix is given by $D_{ij}=k_i\delta_{ij}$. The graph Laplacian is defined as $L_{ij}=D_{ij}-A_{ij}$. These two operators are related through $T+D^{-1}L=I$ Since $T$ and $D^{-1}L$ are linearly related, they commute and share the same eigenvectors. Furthermore, their eigenvalues are directly related, as follows from the above identity.
For a simple random walk, the transition rate from $i$ to $j$ is $w_{i\to j}=T_{ij}$. In other words, from the master equation, we have
\begin{equation}
\begin{split}
\dot{p}_i(t)&=-\sum_{j}w_{i\to j}p_{i}(t)+\sum_jw_{j\to i}p_j(t)\\
&=-\sum_jT_{ij}p_i(t)+\sum_jT_{ji}p_j(t)\\
&=-p_i(t)+\sum_jT_{ji}p_j(t).
\end{split}
\end{equation}
Then we have the transition probability from $i$ to $j$ at time $t$ satisfies:
\begin{equation} 
p_j(t+1)=\sum_i p_i(t)T_{ij},
\end{equation}
or in the vector notation $p(t+1)=p(t)T$. This is equivalent to a diffusion process as follows: let us denote the material content of each node by $x_i(t)$. At each moment the amount to leave the site $j$ during the time $\Delta t$ is $k_jx_j(t)\Delta t$, and the remaining amount there is $x_j(t)-k_jx_j(t)\Delta t$. The probability of transfer from $j$ to $i$ is therefore $k_jx_j(t)w_{j\to i}\Delta t=k_jx_j(t) T_{ji}\Delta t=A_{ji}x_j(t)\Delta t=A_{ij}x_j(t)\Delta t$. Then the amount of $x_i(t+\Delta t)$ is
\begin{equation}
\Delta x_i(t)=-k_ix_i(t)\Delta t+\sum_j A_{ji}x_j(t)\Delta t,
\end{equation}
or
\begin{equation}
\dot{x}_i(t)=-k_ix_i(t)+\sum_j A_{ji}x_j(t).
\end{equation}
The evolution of the random walk can be obtained by iterating the transition equation, yielding $p(t)=p(0)T^t$ which provides the exact time evolution of the probability distribution. The spectral properties of the transition matrix therefore play an important role in determining the dynamics of the random walk. Let $\mu$ and $\phi_\mu$ denote the eigenvalues and corresponding eigenvectors of $T$, respectively. Similarly, we denote the eigenvalues and eigenvectors of the graph Laplacian $L$ by $\lambda$ and $\psi_\lambda$, respectively. The corresponding spectral densities are defined as $\rho_T(\mu)= 1/N\sum_{\mu'} \delta(\mu'-\mu)$ and $\rho_L(\lambda)= 1/N \sum_{\lambda'} \delta(\lambda'-\lambda)$.
The return probability $p_{ii}(t)$, which describes the probability that a random walker returns to its initial node $i$ after $t$ steps, can be expressed in terms of the eigenvalues and eigenvectors of the transition matrix as $p_{ii}(t)=\sum_{\mu} |\phi_i(\mu)|^2 \mu^t$ Applying the discrete Laplace transform defined in Eq.~\ref{eq:B3}, we obtain
\begin{equation}
\begin{split}
p_{ii}(\lambda)&=\sum_{t=0}^{\infty} \lambda^t p_{ii}(t)=\sum_{t=0}^{\infty} \lambda^t \sum_{\mu} |\phi_i(\mu)|^2 \mu^t\\
&= \sum_{\mu} \left(\sum_{t=0}^{\infty} (\mu\lambda)^t \right)|\phi_i(\mu)|^2=\sum_{\mu}\frac{|\phi_i(\mu)|^2}{1-\lambda\mu}\\
&=\int \text{d}\mu \frac{\rho_i(\mu)}{1-\lambda\mu}.     
\end{split}
\end{equation}
Here, $\rho_i(\mu)$ denotes the local spectral density associated with the transition matrix~\cite{Burioni2005, Barrat2008}. The singularities of the Laplace-transformed return probability provide information about the long-time behavior of the corresponding process. In particular, the spectral dimension $d_s $ characterizes the behavior of the spectral density near the largest eigenvalue, $\mu\to 1$, and is defined through the asymptotic relation
\begin{equation}
\rho(\mu)=(1-\mu)^{ds/2-1}.
\end{equation}
Thus, the spectral dimension provides a connection between the spectral properties of a network and the long-time behavior of diffusion processes on it~\cite{Burioni2005, habibollahi2023critical}.
We now consider the Shannon entropy associated with a diffusion process initiated at node $i$. Let $P_{ij}(t)$ denote the probability that a random walker starting from node $i$ reaches node $j$ after $t$ time steps. The corresponding Shannon entropy is defined as
\begin{equation}
\mathcal{S}_i(t)=-\sum_jP_{ij}(t)\log\left[P_{ij}(t)\right],
\end{equation}
This quantity measures the uncertainty in the position of the walker at time $t$, given its initial position at node $i$. To characterize the average spreading of the random walk over the entire network, we further average this entropy over all possible initial nodes. The resulting mean entropy is given by
\begin{equation}
\begin{split}
\mathcal{S}(t)\equiv \frac{1}{N}\sum_i\mathcal{S}_i(t)&=-\frac{1}{N}\sum_{ij}P_{ij}(t)\log\left[P_{ij}\right]\\
&=-\frac{1}{N}\sum_{ij}(T^t)_{ij}\log\left[(T^t)_{ij}\right]
\end{split}
\end{equation}
Since the transition probabilities are determined by the transition matrix, the probability matrix can be expressed as $P(t)=T^t$, where the initial condition corresponds to the identity matrix~\cite{shannon1948mathematical}. Consequently, the average entropy can also be written directly in terms of the elements of the transition matrix.
To obtain a spectral representation of the entropy, we consider the dynamics in the eigenvector basis of $T$. In this representation, the initial state is expressed in terms of an eigenvector associated with the eigenvalue $\mu_0$. It is worth noting that the Shannon entropy depends on the basis in which the probability distribution is represented. The probability associated with node $j$, for this initial configuration, is therefore written as
\begin{equation}
\begin{split}
P_{j\mu_0}(t)&\equiv =\left[T^t\left|\mu_0\right\rangle\right]_j=\mu_0^t\phi_{\mu_0,j}.
\end{split} 
\end{equation}
Using this expression, the corresponding entropy is defined as
\begin{equation}
\begin{split}
\mathcal{S}_T(t)&\equiv -\frac{1}{N}\sum_{\mu_0j}P_{\mu_0j}(t)\log\left[P_{\mu_0j}\right]\\
\end{split}
\end{equation}
which can be expressed in terms of the eigenvalues and eigenvector components as
\begin{equation}
\begin{split}
\mathcal{S}_T(t) 
&=-\frac{1}{N}\sum_{\mu_0j}\mu_j^t\phi_{\mu_0,j}\log\left(\mu^t_j\phi_{\mu_0,j}\right).
\end{split}
\end{equation}
Finally, applying the discrete Laplace transform to this expression gives
\begin{equation}
\begin{split}
\mathcal{S}_T(\lambda)&=-\frac{\lambda}{N}\sum_{\mu_0j}\left[\frac{\phi_{\mu_0,j}\mu_0\log\mu_0}{(1-\lambda\mu_0)^2}+\frac{\mu_0\phi_{\mu_0,j}\log\phi_{\mu_0,j}}{1-\lambda\mu_0}\right]\\
&=-\frac{\lambda}{N}\sum_j\int\text{d}\mu\rho(\mu)\left[\frac{\phi_{\mu,j}\mu\log\mu}{(1-\lambda\mu)^2}+\frac{\mu\phi_{\mu,j}\log\phi_{\mu,j}}{1-\lambda\mu}\right]\\
&=\lambda\int\text{d}\mu\rho(\mu)\left[-\frac{A_\mu\mu\log\mu}{(1-\lambda\mu)^2}+\frac{\mu\mathcal{S}_\mu}{1-\lambda\mu}\right],
\end{split}
\label{eq:B15}
\end{equation}
By introducing the quantities $\mathcal{S}_\mu\equiv-\frac{1}{N}\sum_j\phi_{\mu,j}\log\phi_{\mu,j}$, and $A_\mu\equiv \frac{1}{N}\sum_j\phi_{\mu,j}$
the spectral representation of the entropy can be written in terms of the spectral density and these eigenvector-dependent quantities, as shown in the final expression of Eq.~\ref{eq:B15}.

\end{document}